\documentclass[aps,prb,reprint,superscriptaddress]{revtex4-2}
\usepackage{graphicx}
\usepackage{amsmath}
\usepackage{amssymb}
\usepackage{bm}

\begin{document}

\title{Theoretical formalism of kinetic arrest of a first-order phase transition in C15 CeFe$_2$-based alloys}

\author{Sindhunil Barman Roy}
\email{sindhunilbroy@gmail.com}
\affiliation{Department of Physics, Ramakrishna Mission Vivekananda Educational and Research Institute, Belur Math, Howrah 711202, India}
\affiliation{Department of Physics, Indian Institute of Technology Bombay, Powai, Mumbai 400076, India}
\affiliation{UGC-DAE Consortium for Scientific Research, University Campus, Khandwa Road, Indore 452013, India}

\date{December 7, 2026}

\begin{abstract}
We develop a mesoscopic continuum theoretical formalism for the kinetic arrest of the first-order ferromagnetic-to-antiferromagnetic (FM-to-AFM) phase transition in doped C15 Laves-phase CeFe$_2$ alloys. We identify the normalized spontaneous ferromagnetic magnetization, coupled directly to the rhombohedral lattice distortion and external magnetic field, as the coarse-grained scalar order parameter $\phi(\mathbf{r},t)$. We then construct a field-modified sixth-order Landau free-energy functional integrated with an Imry--Wortis quenched disorder landscape and Khachaturyan non-local transformation-strain elasticity. Our formulation decouples the thermodynamic driving force from the magnetostructural activation barrier and yields an explicit dynamic criterion for the kinetic arrest boundary $T_K(H,R)$ by comparing the thermally activated order-parameter relaxation time against the finite thermal sweep timescale. Numerical solutions of the stochastic Time-Dependent Ginzburg--Landau (TDGL) equations across zero-field-cooled (ZFC), field-cooled-cooling (FCC), and field-cooled-warming (FCW) protocols reproduce the critical magnetic field threshold for kinetic arrest, the progressive stabilization of a non-ergodic FM--AFM phase-coexisting magnetic glass up to $H = 40\text{ kOe}$, and the systematic cooling-rate dependence observed experimentally in $\text{Ce(Fe}_{0.96}\text{Ru}_{0.04}\text{)}_2$.
\end{abstract}

\maketitle

\section{Introduction}
The cubic C15 Laves-phase intermetallic compound $\text{CeFe}_2$ ($T_C \approx 230\text{--}235\text{ K}$, saturation moment $\mu_s \approx 2.3\,\mu_B/\text{f.u.}$) has remained one of the most enigmatic itinerant magnets in condensed matter physics over the past five decades \cite{roy1989a,roy1989b,konishi2000}. Unlike standard rare-earth-iron Laves phases where localized trivalent $4f$ moments couple parallel to the Fe sublattice, the Ce $4f$ states in $\text{CeFe}_2$ lie close to the Fermi level and hybridize strongly with the Fe $3d$ and Ce $5d$ conduction bands, leading to a contracted lattice parameter, antiparallel Ce--Fe moment alignment, and a pronounced mixed-valent state \cite{roy1989a,eriksson1988}. Even today, resolving the quantitative partitioning of spin and orbital moments between the Ce $4f$ and Fe $3d$ shells and reconciling discrepancies between polarized-neutron diffraction, x-ray magnetic circular dichroism (XMCD), and single-determinant density functional theory requires advanced relativistic multi-impurity dynamical mean-field treatments incorporating bath-mediated configuration mixing \cite{roy1989a}. Because of this delicate balance between $4f$--$3d$ hybridization, itinerant band magnetism, and local Coulomb correlations, the ferromagnetic (FM) ground state of stoichiometric $\text{CeFe}_2$ sits right on the brink of a magnetic and structural instability \cite{roy1989a,roy1989b}.

This underlying instability is dramatically exposed when small concentrations ($x < 0.10$) of substitutional dopants such as Co, Al, Ru, Ir, Os, or Re are introduced onto the Fe sublattice \cite{roy1989b,manekar2000,chattopadhyay2005}. In their studies on pseudobinary $\text{Ce(Fe}_{1-x}\text{M}_x\text{)}_2$ alloys, Roy and Coles mapped out the generic composition-temperature ($x$--$T$) magnetic phase diagram, demonstrating that while the high-temperature paramagnetic-to-ferromagnetic transition at $T_C(x)$ remains continuous, a second, lower-temperature transition emerges at $T_N(x)$ wherein ferromagnetism collapses into an antiferromagnetic (AFM) state \cite{roy1989b,kennedy1988}. Subsequent neutron scattering, resonant magnetic x-ray scattering, microcalorimetry, and single-crystal studies across several research groups, notably by Paolasini, Canfield, and collaborators, along with high-pressure comparative investigations \cite{paolasini1998,paolasini2008,janssen2007,wang2012}, confirmed this universal phase topology. Other studies also established that the low-temperature FM-to-AFM transformation is a strongly coupled magnetostructural first-order phase transition (FOPT), accompanied by a discontinuous cubic-to-rhombohedral lattice distortion and superzone-gap reconstruction at the Fermi surface \cite{roy1989b,chattopadhyay2005,kennedy1990}.Furthermore, application of an external magnetic field $H$ below $T_N$ reverses this instability via a sharp, hysteretic first-order metamagnetic (AFM-to-FM) transition across the $H$--$T$ phase plane \cite{manekar2000,chattopadhyay2003}.

A significant development in understanding non-equilibrium phase transitions in magnetic solids emerged from detailed thermomagnetic history and relaxation studies on doped $\text{CeFe}_2$, particularly $\text{Ce(Fe}_{0.96}\text{Ru}_{0.04}\text{)}_2$ and $\text{Ce(Fe}_{0.96}\text{Al}_{0.04}\text{)}_2$ \cite{chattopadhyay2005,manekar2001,chattopadhyay2008}. When cooled across $T_N(H)$ in magnetic fields exceeding a critical threshold ($H \ge 15\text{ kOe}$ in $\text{Ce(Fe}_{0.96}\text{Ru}_{0.04}\text{)}_2$), the first-order FM-to-AFM transformation fails to complete \cite{chattopadhyay2005}. Instead, the growth of the equilibrium AFM phase out of the supercooled FM matrix is viscously retarded, freezing the system below a field-dependent kinetic arrest temperature $T_K(H)$ into a non-ergodic, phase-coexisting ``magnetic glass'' state \cite{chattopadhyay2005,chattopadhyay2008}. Unlike conventional spin glasses driven by frustrated random exchange interactions, this magnetic glass is made of mesoscopic, kinetically arrested FM and AFM domains \cite{chattopadhyay2005,roy2004}. Its magnetization relaxes according to a stretched-exponential Kohlrausch--Williams--Watt law with a relaxation time $\tau(T)$ that diverges at low temperatures. This behavior produces strong cooling-rate effects, asymmetric minor hysteresis loops, and clear thermomagnetic irreversibility across ZFC, FCC, and FCW protocols \cite{chattopadhyay2005,manekar2001,chattopadhyay2008}.

Doped $\text{CeFe}_2$ alloys have been extensively studied experimentally, and kinetic arrest is now recognized as a unifying paradigm across colossal magnetoresistive manganites, magnetocaloric $\text{Gd}_5\text{Ge}_4$, Heusler shape-memory alloys, and correlated Mott oxides such as $\text{V}_2\text{O}_3$ \cite{roy2013,barmanroy2026}. Even so, interpretations of the arrested state in $\text{CeFe}_2$-based pseudobinaries (and for that matter in any other system) have mainly relied on heuristic free-energy arguments and schematic $H$--$T$ phase diagrams that compare the supercooling spinodal $T^*(H)$ with the arrest line $T_K(H)$ \cite{chattopadhyay2005,chattopadhyay2008}. A systematic, quantitative continuum theoretical formalism capable of deriving the $H$--$T$ phase boundaries, decoupling the thermodynamic driving force from the magnetostructural activation barrier, incorporating quenched substitutional disorder, and simulating real-time ZFC, FCC, and FCW magnetization protocols in doped $\text{CeFe}_2$ has remained lacking.

In this paper, we bridge this gap by developing a comprehensive mesoscopic continuum theory for the kinetic arrest of the first-order FM-to-AFM transition in C15 $\text{CeFe}_2$-based alloys. Building upon our recent time-dependent Ginzburg--Landau (TDGL) and Imry--Wortis--KJMA framework formulated for strained $\text{V}_2\text{O}_3$ films \cite{barmanroy2026}, we adapt the sixth-order Landau free-energy functional to bulk polycrystalline $\text{Ce(Fe}_{1-x}\text{M}_x\text{)}_2$ by identifying the normalized spontaneous ferromagnetic magnetization (coupled directly to the rhombohedral lattice distortion and applied magnetic field) as the primary order parameter. In the present work, we focus specifically on the temperature-dependent and cooling-rate-dependent magnetization protocols across the $H$--$T$ phase diagram, reproducing the hallmark experimental results of Chattopadhyay, Roy, and Chaddah on $\text{Ce(Fe}_{0.96}\text{Ru}_{0.04}\text{)}_2$ [Figs.~1 and 2 of Ref.~\cite{chattopadhyay2005}]. A detailed theoretical treatment of isothermal magnetic-field-induced metamagnetism, minor hysteresis loops, and stretched-exponential time relaxation at fixed temperatures will be presented in a subsequent companion study.

\section{Prior theoretical works and their limitations}
To place our continuum dynamical framework in its proper theoretical context, it is essential to review the two foundational thermodynamic models historically invoked to explain discontinuous magnetic phase transitions and phase coexistence in solids---namely, the Bean--Rodbell magnetoelastic theory \cite{bean1962} and the Imry--Wortis theory of disorder-broadened first-order phase transitions \cite{imry1979}---and to clarify why neither framework, by itself, can account for the phenomenon of kinetic arrest.

\subsection{Bean--Rodbell model of first-order magnetic transitions}
The classical microscopic framework for thermally and field-driven first-order magnetic phase transitions is the magnetoelastic exchange-striction model introduced by Bean and Rodbell \cite{bean1962}. Originally formulated to describe the discontinuous paramagnetic-to-ferromagnetic transition in MnAs and subsequently extended to magnetocaloric intermetallics and competing FM--AFM systems, the Bean--Rodbell formalism assumes that the magnetic exchange energy depends sensitively on the interatomic spacing or unit-cell volume strain $\omega = \Delta V / V_0$:
\begin{equation}
T_0(\omega) = T_0(0)(1 + \beta \omega),
\end{equation}
where $T_0(0)$ is the unstrained ordering temperature and $\beta$ parametrizes the volume sensitivity of the exchange interaction. Minimizing the total Gibbs free energy---comprising the exchange energy, the spin entropy, the harmonic elastic strain energy $\omega^2/(2\kappa_T)$ (with isothermal compressibility $\kappa_T$), and the Zeeman energy $-MH$ with respect to $\omega$---generates an effective negative fourth-order term in the free-energy expansion in powers of the order parameter. When the dimensionless magnetoelastic coupling parameter $\eta$ (proportional to $\kappa_T \beta^2 T_0$) exceeds unity ($\eta > 1$), the transition changes from continuous (second-order) to discontinuous (first-order), accompanied by a latent heat, a discontinuous jump in lattice volume, and well-defined equilibrium spinodal limits of supercooling and superheating.

In C15 $\text{CeFe}_2$-based alloys, neutron diffraction and thermal expansion studies confirm that the FM-to-AFM transition at $T_N$ is indeed accompanied by a discontinuous unit-cell volume change and a cubic-to-rhombohedral lattice distortion \cite{chattopadhyay2005,kennedy1990}, making Bean--Rodbell-type magnetoelastic coupling directly relevant to the equilibrium energetics of the transition. Nevertheless, the Bean--Rodbell theory is a purely equilibrium, spatially homogeneous mean-field model. In an ideal homogeneous crystal governed solely by Bean--Rodbell thermodynamics, the entire sample transforms abruptly once the cooling trajectory crosses the lower spinodal boundary $T^*(H)$, where the metastable free-energy minimum completely disappears and the intrinsic barrier vanishes. Consequently, the Bean--Rodbell model contains no spatial disorder landscape to sustain equilibrium phase coexistence across wide temperature windows and possesses no dynamical mechanism to arrest the transformation before $T^*(H)$ is reached.

\subsection{Imry--Wortis theory of disorder-broadened first-order phase transitions}
In real substitutional alloys such as $\text{Ce(Fe}_{1-x}\text{M}_x\text{)}_2$, quenched chemical randomness and local lattice strain inevitably break translational invariance. Imry and Wortis showed that quenched disorder coupled linearly to local energy density acts like a random field on the order parameter and strongly alters a first-order phase transition \cite{imry1979}. By dividing the solid into correlated mesoscopic regions of characteristic length scale $\xi_{\text{dis}}$, quenched compositional fluctuations produce a spatial distribution of local transition temperatures $T_N(\mathbf{r}) = T_N^0 + \delta T_N(\mathbf{r})$ around the bulk average $T_N^0$.

Within the Imry--Wortis picture, the sharp macroscopic discontinuity of a clean FOPT is smeared into a rounded transition spread over a finite temperature-field band, directly explaining why micro-Hall probe imaging \cite{roy2004}, specific heat, and magnetization measurements in doped $\text{CeFe}_2$ reveal mesoscopic coexistence of FM and AFM patches across the transition region even in high-quality samples \cite{chattopadhyay2005,chattopadhyay2003}. Furthermore, local regions with favorable $\delta T_N(\mathbf{r})$ act as heterogeneous nucleation centers that lower the local nucleation threshold and account for the separation between transition onset lines ($T_{ND}(H)$, $T_{NI}(H)$) and global metastability limits ($T^*(H)$, $T^{**}(H)$) \cite{chattopadhyay2008}. However, the Imry--Wortis formulation remains strictly an equilibrium statistical-mechanical framework: it treats each correlated domain as reaching its local thermodynamic ground state instantaneously as $T$ or $H$ crosses the local threshold $T_N(\mathbf{r})$, without accounting for viscous barrier crossing, interface pinning, or finite observation timescales.

\subsection{Inability of static equilibrium frameworks to explain kinetic arrest}
While Bean--Rodbell magnetoelastic coupling explains the first-order discontinuity and Imry--Wortis disorder explains the static smearing and spatial phase coexistence across $T_N(H)$, neither theory can account for the hallmark experimental signatures of kinetic arrest observed in doped $\text{CeFe}_2$ at high magnetic fields \cite{chattopadhyay2005,chattopadhyay2008}:
\begin{enumerate}
\item \emph{Divergence of relaxation time and non-ergodicity:} In equilibrium thermodynamics (both Bean--Rodbell and Imry--Wortis), lowering the temperature below the supercooling spinodal $T^*(H)$ destabilizes the high-temperature FM minimum completely, forcing full conversion to the equilibrium AFM state. Experimentally in $\text{Ce(Fe}_{0.96}\text{Ru}_{0.04}\text{)}_2$ at $H > 15\text{ kOe}$, however, the system freezes below $T_K(H) > T^*(H)$ with a substantial fraction of the supercooled FM phase permanently trapped down to $5\text{ K}$, while the magnetization relaxation time $\tau(T)$ diverges in a stretched-exponential manner \cite{chattopadhyay2005}.
\item \emph{Cooling-rate and protocol dependence (ZFC vs.\ FCC vs.\ FCW):} Static free-energy minimization predicts unique equilibrium states independent of thermal sweep rate $dT/dt$, whereas FCC magnetization in doped $\text{CeFe}_2$ depends sensitively on cooling rate ($0.2$ to $2.0\text{ K/min}$) and exhibits pronounced bifurcation between ZFC and FCW trajectories \cite{chattopadhyay2005}.
\item \emph{Decoupling of thermodynamic driving force from kinetic barrier:} In both static theories, cooling deeper below $T_N(H)$ increases the thermodynamic driving force $|\Delta f(T,H)|$ favoring the AFM phase, which intuitively accelerates transformation. In reality, because the applied magnetic field suppresses $T_N(H)$ to low temperatures where thermal fluctuations $k_B T$ are small while simultaneously elevating the magnetostructural activation barrier, the ratio $\Delta f^{\ddagger}(T,H)/(k_B T)$ diverges (see below in Section. III), driving the interface mobility exponentially to zero.
\end{enumerate}

Overcoming these limitations requires elevating the Bean--Rodbell magnetoelastic landscape and the Imry--Wortis quenched disorder distribution into a non-equilibrium, spatially resolved dynamical formalism. In Sec.~III, we construct this unified Time-Dependent Ginzburg--Landau (TDGL) framework for C15 $\text{CeFe}_2$-based alloys.

\section{Theoretical formalism}

\subsection{Coarse-grained order parameter and coupled magnetostructural degrees of freedom}
In doped C15 $\text{CeFe}_2$ alloys such as $\text{Ce(Fe}_{0.96}\text{Ru}_{0.04}\text{)}_2$, the first-order transition near $T_N \approx 60\text{--}70\text{ K}$ (in low fields) involves the simultaneous coupling of three physical sectors \cite{roy1989b,chattopadhyay2005,kennedy1990}: (i) the macroscopic ferromagnetic magnetization $M_{\text{FM}}$, which drops abruptly upon entering the antiferromagnetic state; (ii) the staggered antiferromagnetic sublattice order parameter $L_{\text{AFM}}$; and (iii) a symmetry-breaking rhombohedral lattice distortion $\epsilon_R$ accompanied by a discontinuous unit-cell volume contraction $\Delta V / V_0$. Because biquadratic and trilinear magnetostructural invariants of the form $-\gamma_1 M_{\text{FM}}^2 L_{\text{AFM}}^2 - \gamma_2 \epsilon_R M_{\text{FM}}^2$ lock these degrees of freedom together across the first-order phase boundary, the transformation can be represented by a single coarse-grained scalar mesoscopic order parameter $\phi(\mathbf{r},t) \in [0,1]$ defined over a coarse-graining volume $V_{\text{cg}} \sim \xi_0^3$ (where $\xi_0$ is the bare magnetic correlation length):
\begin{equation}
\phi(\mathbf{r},t) \equiv \frac{M_{\text{FM}}(\mathbf{r},t)}{M_s(T)},
\end{equation}
where $M_s(T)$ is the local saturation magnetization of the parent ferromagnetic state. In this normalized representation: $\phi = 1$ denotes the high-temperature cubic ferromagnetic phase, $\phi = 0$ denotes the low-temperature rhombohedral antiferromagnetic phase (whose small induced susceptibility contribution $M_{\text{AFM}}(T,H) = \chi_{\text{AFM}}(T)H$ is accounted for explicitly when computing total magnetization), and $0 < \phi < 1$ represents the local ferromagnetic volume fraction within a mesoscopic cell.

\subsection{Field-modified 2-4-6 Landau free-energy density and analytical phase boundaries}
Adapting our sixth-order Landau polynomial formalism developed for strained $\text{V}_2\text{O}_3$ films \cite{barmanroy2026} to magnetic-field-tuned bulk $\text{Ce(Fe}_{1-x}\text{M}_x\text{)}_2$, the local bulk free-energy density $f_0(\phi,T,H)$ in the presence of an external magnetic field $H$ is written as
\begin{equation}
f_0(\phi,T,H) = \frac{a(T)}{2}\phi^2 - \frac{b}{4}\phi^4 + \frac{c}{6}\phi^6 - h\phi,
\end{equation}
where $b > 0$ and $c > 0$ are phenomenological coefficients ensuring a first-order energy landscape and global stability at large $\phi$, respectively, and $h \equiv \mu_0 M_s H > 0$ represents the linear Zeeman coupling that stabilizes the ferromagnetic state ($\phi \approx 1$) against the antiferromagnetic state ($\phi \approx 0$). Thermal stabilization of the high-temperature FM phase is encoded in the quadratic coefficient
\begin{equation}
a(T) = a_0(T_0 - T)
\end{equation}
with $a_0 > 0$, where $T_0$ denotes the zero-field upper spinodal temperature on warming.

In zero magnetic field ($h = 0$), the stationary condition $\partial f_0/\partial\phi = \phi(a(T) - b\phi^2 + c\phi^4) = 0$ yields the AFM minimum $\phi_1 = 0$ and the non-trivial roots $\phi_{\pm}^2(T) = [b \pm \sqrt{b^2 - 4a(T)c}]/(2c)$. Equal free energy between the competing minima, $f_0(\phi_+, T_N^0) = f_0(0, T_N^0) = 0$, fixes the zero-field equilibrium transition temperature $T_N^0$ and equilibrium order-parameter jump $\phi_c$:
\begin{equation}
T_N^0 = T_0 - \frac{3b^2}{16a_0 c}, \qquad \phi_c = \sqrt{\frac{3b}{4c}},
\end{equation}
while the zero-field supercooling spinodal $T^*(0)$ (where the discriminant $b^2 - 4a(T)c$ vanishes and the FM minimum ceases to exist) and upper heating spinodal $T^{**}(0)$ are given by
\begin{equation}
T^*(0) = T_0 - \frac{b^2}{4a_0 c}, \qquad T^{**}(0) = T_0.
\end{equation}

When a finite magnetic field $H$ ($h = \mu_0 M_s H > 0$) is applied, the Zeeman term $-h\phi$ tilts the free-energy landscape in favor of the ferromagnetic state, shifting both local minima and the saddle point $\phi_-(T,h)$ governed by $a(T)\phi - b\phi^3 + c\phi^5 = h$. Expanding to leading order around the coexistence condition $f_0(\phi_+, T_N, h) = f_0(\phi_1, T_N, h)$ yields the field-induced depression of the equilibrium FM--AFM transition temperature $T_N(H)$ (the magnetic Clausius--Clapeyron relation):
\begin{equation}
T_N(H) \approx T_N^0 - \frac{\mu_0 \Delta M}{\Delta S} H \approx T_N^0 - \frac{2\mu_0 M_s}{a_0 \phi_c} H,
\end{equation}
where $\Delta M \approx M_s \phi_c$ and $\Delta S = (a_0/2)\phi_c^2$ are the discontinuous magnetization and entropy jumps across the transition. Simultaneously, the finite field shifts the AFM minimum slightly to $\phi_1(T,h) \approx h/a(T)$ and depresses the supercooling spinodal $T^*(H)$ to lower temperatures:
\begin{equation}
T^*(H) \approx T^*(0) - \gamma_* H^{2/3} \quad (\text{for weak/moderate } H),
\end{equation}
with $\gamma_* > 0$ determined by the curvature at the inflection point $\phi_{\text{sp}} = \sqrt{b/(2c)}$. Above a critical field $H_{\text{cr}}$ where $T^*(H_{\text{cr}}) \to 0$, the ferromagnetic local minimum remains metastable down to $T = 0\text{ K}$.

\subsection{Decoupling thermodynamic driving force and kinetic activation barrier}
A central requirement for modeling kinetic arrest is separating the thermodynamic driving force $\Delta f(T,H)$ from the intrinsic free-energy activation barrier $\Delta f^{\ddagger}(T,H)$ along the cooling trajectory:
\begin{align}
\Delta f(T,H) &= f_0(\phi_1, T, H) - f_0(\phi_+, T, H), \\
\Delta f^{\ddagger}(T,H) &= f_0(\phi_-, T, H) - f_0(\phi_+, T, H).
\end{align}
In zero field, $\Delta f^{\ddagger}(T,0) = [b^2 - 4a_0(T_0 - T)c]^{3/2}/(12c^2)$, which vanishes smoothly as $T \to T^*(0)$. Under a finite applied field $H$, however, the Zeeman term $-h\phi$ raises the free energy of the saddle point $\phi_-$ relative to the FM minimum $\phi_+$ by $\delta(\Delta f^{\ddagger}) \approx (\phi_+ - \phi_-)\mu_0 M_s H$, so that at any fixed temperature $T < T_N(H)$ the effective intrinsic barrier is enhanced:
\begin{equation}
\Delta f^{\ddagger}(T,H) \approx \Delta f^{\ddagger}(T,0) + (\phi_+ - \phi_-)\mu_0 M_s H.
\end{equation}
Crucially, because $H$ suppresses $T_N(H)$ toward low temperatures (e.g., from $\sim 65\text{ K}$ at $H = 5\text{ kOe}$ down to $\sim 20\text{--}35\text{ K}$ at $H = 20\text{--}39\text{ kOe}$ in $\text{Ce(Fe}_{0.96}\text{Ru}_{0.04}\text{)}_2$ \cite{chattopadhyay2005}), the system enters the supercooled regime at much lower thermal energy $k_B T$ while facing a field-elevated barrier $\Delta f^{\ddagger}(T,H) + U_{\text{el}}$, causing the Arrhenius exponent $[\Delta f^{\ddagger}(T,H) + U_{\text{el}}]/(k_B T)$ to diverge before $T^*(H)$ is reached.

\subsection{Quenched disorder (Imry--Wortis landscape) and long-range magnetoelastic strain}
To capture the intrinsic spatial broadening of the FM-to-AFM transition in polycrystalline $\text{Ce(Fe}_{0.96}\text{Ru}_{0.04}\text{)}_2$ \cite{chattopadhyay2005,roy2004}, we incorporate an Imry--Wortis quenched disorder field \cite{imry1979} directly into the local transition temperature $T_N(\mathbf{r}) = T_N^0 + \delta T_c(\mathbf{r})$:
\begin{equation}
a(\mathbf{r},T) = a_0\bigl[T_0 - T - \delta T_c(\mathbf{r})\bigr],
\end{equation}
where $\delta T_c(\mathbf{r})$ is a zero-mean Gaussian random field with spatial correlation length $\xi_{\text{dis}}$ and disorder width $\sigma_T$:
\begin{equation}
\langle \delta T_c(\mathbf{r}) \rangle = 0, \qquad \langle \delta T_c(\mathbf{r})\delta T_c(\mathbf{r}') \rangle = \sigma_T^2 \exp\!\left(-\frac{|\mathbf{r} - \mathbf{r}'|^2}{2\xi_{\text{dis}}^2}\right).
\end{equation}
Regions with $\delta T_c(\mathbf{r}) > 0$ exhibit a higher local N\'eel temperature and act as preferential nucleation centers for the AFM phase upon cooling, whereas regions with $\delta T_c(\mathbf{r}) < 0$ retain the FM phase to lower temperatures.

Furthermore, because the FM-to-AFM transition in doped $\text{CeFe}_2$ involves a discontinuous cubic-to-rhombohedral lattice distortion and volume contraction $\epsilon_{ij}^0$ \cite{chattopadhyay2005,kennedy1990}, growing AFM domains within an untransformed FM matrix generate long-range internal elastic stresses. Following Khachaturyan's microelasticity theory \cite{khachaturyan1983} and our strained-film formulation \cite{barmanroy2026}, integrating out the elastic displacement fields in Fourier space yields the non-local elastic energy functional
\begin{equation}
F_{\text{el}}[\phi] = \frac{1}{2} \int \frac{d^3k}{(2\pi)^3} B(\mathbf{n}) |\tilde{\phi}(\mathbf{k})|^2,
\end{equation}
where $\mathbf{n} = \mathbf{k}/|\mathbf{k}|$, $\tilde{\phi}(\mathbf{k})$ is the Fourier transform of $\phi(\mathbf{r}) - \overline{\phi}$, and $B(\mathbf{n})$ is the orientation-dependent elastic kernel proportional to $C_{ijkl}\epsilon_{ij}^0 \epsilon_{kl}^0$. Overlapping transformation strain fields between neighboring domains create an inter-domain elastic penalty $U_{\text{el}}(\mathbf{r})$ that impedes domain-wall motion and reinforces phase coexistence.

\subsection{Stochastic TDGL dynamics and dynamic kinetic arrest criterion}
The non-equilibrium spatio-temporal evolution of the coarse-grained order parameter $\phi(\mathbf{r},t)$ during temperature sweeps (ZFC, FCC, and FCW at finite sweep rate $R = |dT/dt|$) is governed by the stochastic Time-Dependent Ginzburg--Landau (TDGL) equation:
\begin{equation}
\frac{\partial \phi(\mathbf{r},t)}{\partial t} = -\Gamma(T,H)\frac{\delta F[\phi]}{\delta \phi(\mathbf{r},t)} + \zeta(\mathbf{r},t),
\end{equation}
where the total free-energy functional is
\begin{equation}
F[\phi] = \int d^3r \left[ f_0(\phi,\mathbf{r},T,H) + \frac{\kappa}{2}|\nabla\phi|^2 \right] + F_{\text{el}}[\phi],
\end{equation}
with gradient energy coefficient $\kappa$, and Gaussian thermal noise $\zeta(\mathbf{r},t)$ obeying the fluctuation-dissipation theorem $\langle \zeta(\mathbf{r},t)\zeta(\mathbf{r}',t') \rangle = 2k_B T \Gamma(T,H)\delta(\mathbf{r}-\mathbf{r}')\delta(t-t')$. The thermally activated kinetic mobility $\Gamma(T,H)$ incorporates the field- and strain-modulated activation barrier:
\begin{equation}
\Gamma(T,H) = \Gamma_0 \exp\!\left[-\frac{\Delta f^{\ddagger}(T,H) + U_{\text{el}}(\mathbf{r})}{k_B T}\right].
\end{equation}
Near a metastable state, the local order-parameter relaxation time scales as $\tau(\mathbf{r};T,H) \approx \tau_0 \exp\bigl[(\Delta f^{\ddagger}(T,H) + U_{\text{el}}(\mathbf{r}))/(k_B T)\bigr]$, where $\tau_0 \sim (\Gamma_0 |f_0''|)^{-1}$ is the microscopic attempt time. During a continuous temperature sweep at rate $R = |dT/dt|$, the effective experimental observation timescale across a characteristic thermal window $\Delta T_{\text{obs}}$ is $t_{\text{exp}} = \Delta T_{\text{obs}}/R$. Kinetic arrest occurs at the dynamic crossover temperature $T_K(H,R)$ where $\tau(T_K,H) \approx t_{\text{exp}}$, yielding the implicit analytical arrest line:
\begin{equation}
T_K(H,R) = \frac{\Delta f^{\ddagger}(T_K,H) + \langle U_{\text{el}} \rangle}{k_B \ln\bigl[\Delta T_{\text{obs}}/(R\tau_0)\bigr]}.
\end{equation}
This criterion transparently governs the critical field threshold ($H_{\text{cr}} \approx 15\text{ kOe}$) where $T_K(H,R)$ crosses above $T^*(H)$, the progressive increase of the arrested FM fraction up to $H = 40\text{ kOe}$, the upward shift of $T_K(H,R)$ with faster cooling rates $R \in \{0.2, 0.7, 2.0\}\text{ K/min}$ at $H = 20\text{ kOe}$, and the thermomagnetic irreversibility between ZFC, FCC, and FCW trajectories. Finally, the macroscopic bulk magnetization (in arbitrary units) is evaluated as
\begin{equation}
M(T,H) = M_s(T)\langle \phi(\mathbf{r},t) \rangle + \chi_{\text{AFM}}(T)H\bigl[1 - \langle \phi(\mathbf{r},t) \rangle\bigr],
\end{equation}
where $\langle \phi(\mathbf{r},t) \rangle = V^{-1}\int \phi(\mathbf{r},t)\,d^3r$ is the ensemble-averaged ferromagnetic volume fraction. Detailed steps of the calculations starting from the coarse-grained order parameter [Eq.~(2)] and local bulk free-energy density [Eq.~(3)] and leading to the macroscopic bulk magnetization [Eq.~(19)] are provided in the Supplemental Material.

\section{Numerical simulations and results}

\subsection{Simulation criteria, calibrated parameters, and numerical challenges}
To test the predictive capability of our continuum TDGL--Imry--Wortis formalism against the benchmark magnetization measurements of Chattopadhyay, Roy, and Chaddah on $\text{Ce(Fe}_{0.96}\text{Ru}_{0.04}\text{)}_2$ \cite{chattopadhyay2005}, we discretize the macroscopic alloy into an ensemble of $N = 5000$ correlated Imry--Wortis mesoscopic cells. Each cell $i$ is assigned a local transition threshold shifted by $\delta T_i$ drawn from a zero-mean Gaussian distribution of standard deviation $\sigma_T = 3.2\text{ K}$, reflecting the intrinsic compositional and strain broadening across the $\sim 15\text{--}20\text{ K}$ transition window observed in polycrystalline $\text{Ce(Fe}_{0.96}\text{Ru}_{0.04}\text{)}_2$ \cite{chattopadhyay2005,roy2004}. All thermal protocols are integrated using discrete temperature increments $\Delta T = 0.25\text{ K}$ (corresponding to a physical dwell time $\Delta t = \Delta T/R$ per step at sweep rate $R = |dT/dt|$), with microscopic attempt frequency $\nu_0 = 1.0 \times 10^{11}\text{ min}^{-1}$ ($\tau_0 \approx 6 \times 10^{-10}\text{ s}$).

Three strict physical criteria govern the numerical simulation across the ZFC, FCC, and FCW protocols: (i) initialization of the ZFC state in the 100\% equilibrium AFM ground state ($\phi_i = 0$) at $T = 5\text{ K}$ after cooling in zero field (where $T_K(0) < T^*(0)$), followed by warming at rate $R$ in applied field $H$; (ii) initialization of the FCC state in the 100\% parent FM state ($\phi_i = 1$) at $T = 100\text{ K}$ in applied field $H$, followed by continuous cooling to $5\text{ K}$ at rate $R$; and (iii) seamless continuation from the final arrested configuration $\phi_i^{\text{FCC}}(5\text{ K})$ upon warming in the same field $H$ to generate the FCW branch. The calibrated model parameters used in our simulations are summarized in Table~\ref{tab:params}.

From a computational and physical standpoint, simulating coupled first-order magnetostructural kinetics across wide temperature-field ranges entails three inherent numerical challenges that must be carefully controlled:
\begin{enumerate}
\item \emph{Stiffness of exponential Arrhenius rates:} Because the transition rate $\nu_0 \exp[-E_{\text{act}}/(k_B T)]$ spans more than fifteen orders of magnitude between $60\text{ K}$ and $5\text{ K}$, explicit Euler integration can suffer from numerical underflow or overshoot unless exact exponential integration $p_{\text{conv}} = 1 - \exp(-\Gamma \Delta t)$ is employed at each discrete step.
\item \emph{Spurious lattice pinning vs.\ continuous disorder:} If the Imry--Wortis disorder width $\sigma_T$ is chosen too narrow relative to $\Delta T$, the simulated transition collapses into unphysical step-like jumps rather than reproducing the smooth $\sim 15\text{ K}$ experimental transformation width \cite{chattopadhyay2005}.
\item \emph{Self-consistent feedback of elastic clamping:} Because the rhombohedral distortion strain energy $U_{\text{el}} \propto (1 - \langle\phi\rangle)$ builds up dynamically as AFM domains nucleate inside the parent FM matrix, omitting this cooperative strain hardening causes the high-field FCC transformation to proceed too rapidly near $T_{ND}(H)$ rather than arresting gradually at $T_K(H)$.
\end{enumerate}

\subsection{Magnetic field evolution of ZFC, FCC, and FCW magnetization curves}
The simulated temperature-dependent magnetization $M(T)$ (in arbitrary units) across ZFC, FCC, and FCW protocols at a fixed sweep rate $|dT/dt| = 2.0\text{ K/min}$ for four representative magnetic fields ($H = 5$, $20$, $30$, and $40\text{ kOe}$) reproduces all qualitative features of the experimental phase evolution reported in Fig.~1 of Chattopadhyay, Roy, and Chaddah \cite{chattopadhyay2005}:

\begin{figure*}[t]
\includegraphics[width=0.88\textwidth]{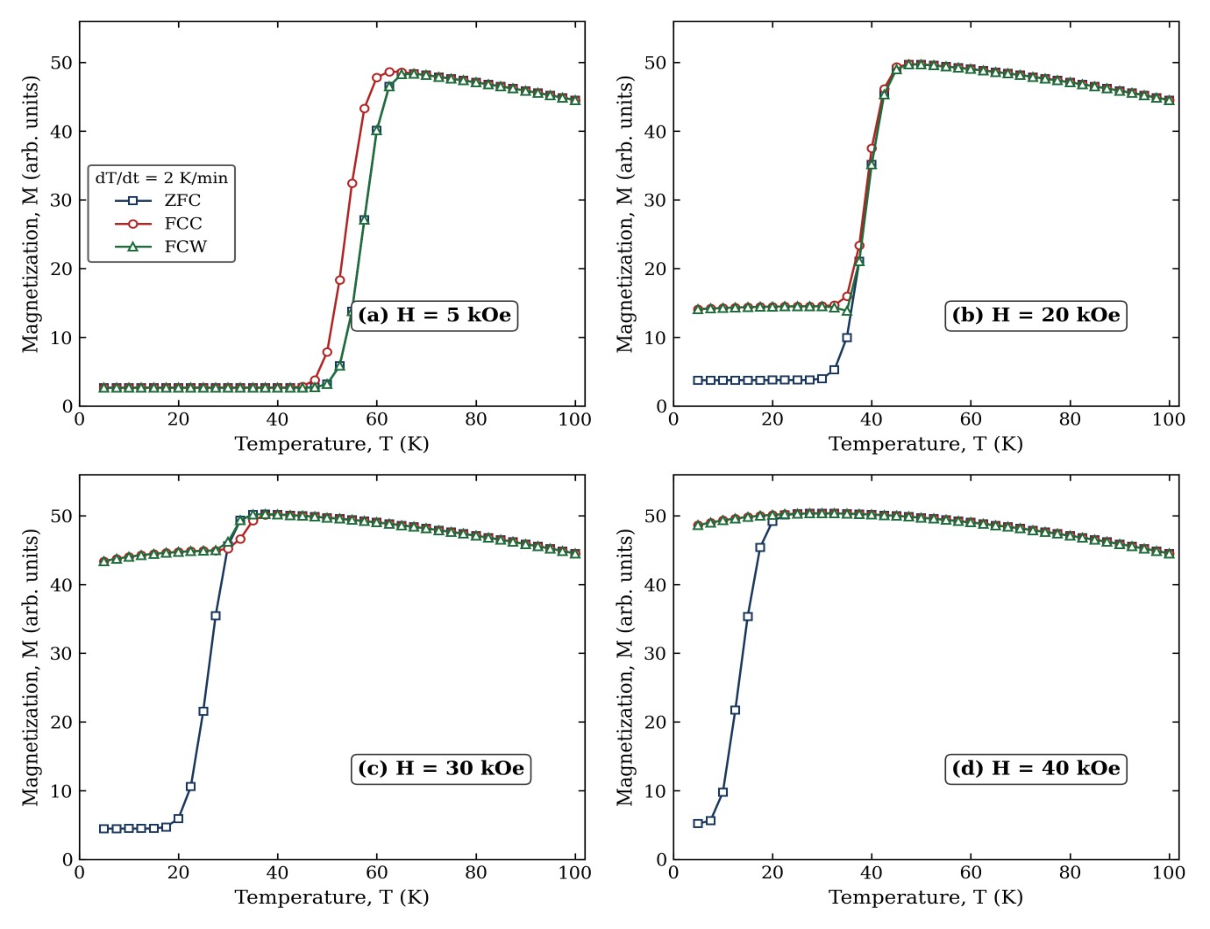}
\caption{\label{fig:MT_fields}Simulated magnetization $M$ (in arbitrary units) versus temperature $T$ under zero-field-cooled (ZFC), field-cooled-cooling (FCC), and field-cooled-warming (FCW) protocols at a fixed sweep rate $|dT/dt| = 2.0\text{ K/min}$ for (a) $H = 5\text{ kOe}$, (b) $H = 20\text{ kOe}$, (c) $H = 30\text{ kOe}$, and (d) $H = 40\text{ kOe}$, qualitatively reproducing Fig.~1 of Ref.~\cite{chattopadhyay2005}.}
\end{figure*}

\begin{enumerate}
\item \emph{Low-field reversible first-order transition ($H = 5\text{ kOe}$):} In an applied field of $5\text{ kOe}$, the FM-to-AFM transition occurs around $50\text{--}62\text{ K}$ with a distinct thermal hysteresis loop between the cooling (FCC) and warming (ZFC/FCW) branches, confirming its first-order character. Because $T_{ND}(5\text{ kOe})$ is relatively high, thermal energy $k_B T$ remains sufficiently large for the system to cross the supercooling spinodal $T^*(5\text{ kOe})$ while $\tau(T,H) \ll t_{\text{exp}}$. Consequently, the FM-to-AFM conversion goes to completion ($\langle\phi\rangle_{5\,\text{K}} = 0.000$), and $M_{\text{FCC}}(T)$ merges with $M_{\text{ZFC}}(T)$ and $M_{\text{FCW}}(T)$ at the low-temperature AFM baseline ($M(5\text{ K}) \approx 2.66\text{ arb.\ units}$) below $48\text{ K}$.
\item \emph{Onset of kinetic arrest and magnetic glass formation ($H = 20\text{ kOe}$):} Above the critical field threshold $H_{\text{cr}} \approx 15\text{ kOe}$, the Zeeman term shifts the transition downward in temperature and elevates the activation barrier such that $T_K(H,R)$ crosses above $T^*(H)$. At $H = 20\text{ kOe}$, $M_{\text{FCC}}(T)$ begins to drop below $\sim 40\text{ K}$ as high-$T_N(\mathbf{r})$ regions nucleate the AFM phase, but below $T_K \approx 22\text{ K}$ the exponential divergence of $\tau(T,H)$ halts further domain-wall propagation. As a result, $M_{\text{FCC}}(T)$ flattens into a non-ergodic plateau ($M_{\text{FCC}}(5\text{ K}) \approx 14.1\text{ arb.\ units}$) well above the equilibrium ZFC baseline ($M_{\text{ZFC}}(5\text{ K}) \approx 3.75\text{ arb.\ units}$), locking in a frozen coexistence of supercooled FM ($\langle\phi\rangle_{5\,\text{K}} \approx 0.231$) and equilibrium AFM ($\sim 76.9\%$) domains. While warming in the FCW protocol, thermal activation unfreezes the arrested FM patches and produces a slight downward relaxation dip toward the equilibrium AFM state. The magnetization then crosses the superheating band near $40\text{--}46\text{ K}$ to rejoin the parent FM curve.
\item \emph{High-field arrest progression ($H = 30\text{ kOe}$ and $H = 40\text{ kOe}$):} Increasing the field to $H = 30\text{ kOe}$ depresses the ZFC AFM-to-FM recovery to $\sim 20\text{--}35\text{ K}$ (starting from $M_{\text{ZFC}}(5\text{ K}) \approx 4.47\text{ arb.\ units}$) while raising the kinetic arrest boundary $T_K(H,R)$ closer to $T_{ND}(H)$. Consequently, only a small fraction of the FM phase converts during FCC before arrest sets in, leaving a predominantly ferromagnetic arrested state ($M_{\text{FCC}}(5\text{ K}) \approx 43.4\text{ arb.\ units}$, $\langle\phi\rangle_{5\,\text{K}} \approx 0.882$) and a shallow de-arrest dip on FCW prior to full recovery. By $H = 40\text{ kOe}$, $T_K(H,R)$ meets $T_{ND}(H)$: the ZFC branch still undergoes a sharp field-assisted AFM-to-FM transition around $10\text{--}22\text{ K}$ (from $M_{\text{ZFC}}(5\text{ K}) \approx 5.19\text{ arb.\ units}$), whereas both FCC and FCW remain completely arrested in the ferromagnetic state ($M_{\text{FCC}}(5\text{ K}) \approx 48.6\text{ arb.\ units}$, $\langle\phi\rangle_{5\,\text{K}} = 1.000$) down to $5\text{ K}$.
\end{enumerate}

\subsection{Cooling-rate dependence of kinetic arrest}
A decisive dynamical fingerprint distinguishing kinetic arrest from static equilibrium phase coexistence is its sensitivity to the thermal cooling rate $R = |dT/dt|$ \cite{chattopadhyay2005}.

\begin{figure}[t]
\includegraphics[width=0.92\columnwidth]{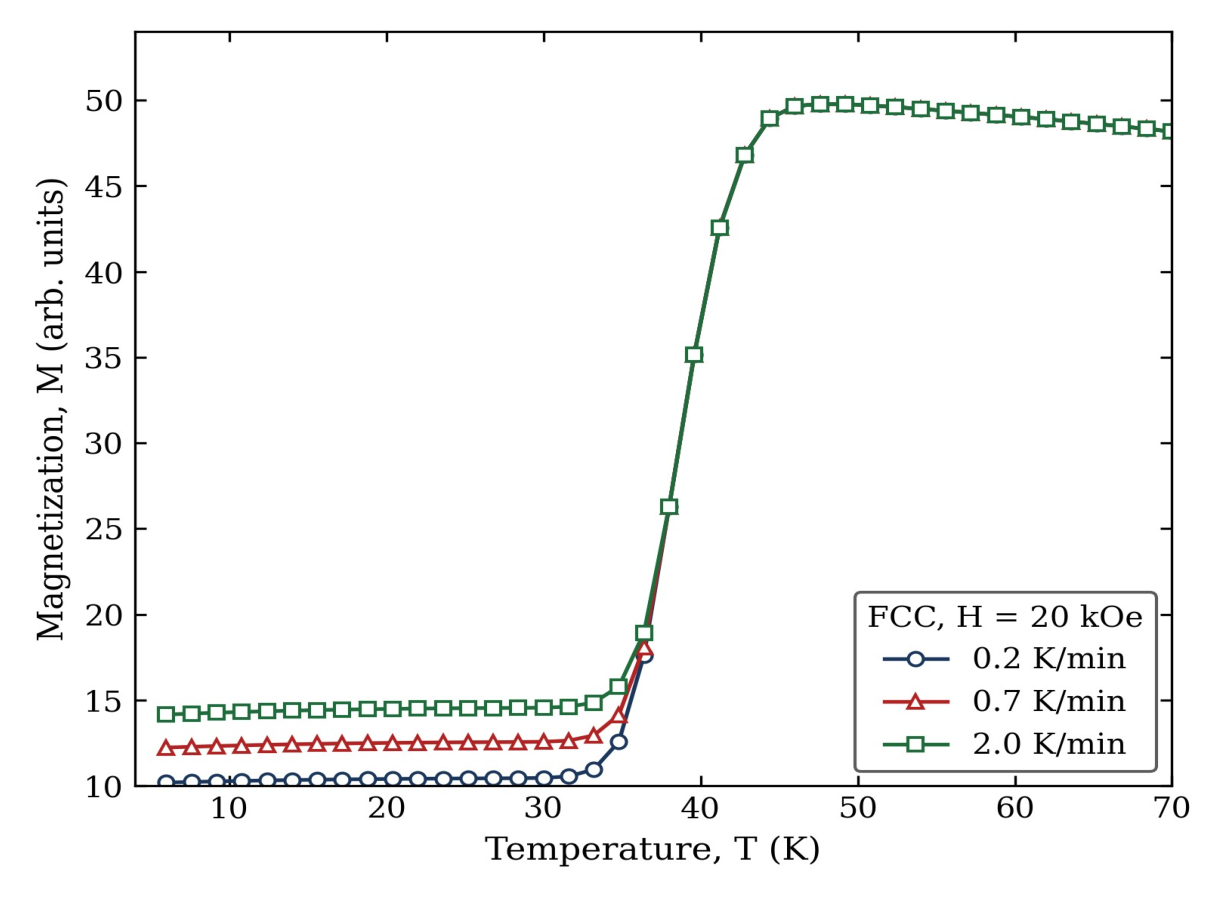}
\caption{\label{fig:cooling_rate}Simulated cooling-rate dependence of the field-cooled-cooling (FCC) magnetization $M(T)$ (in arbitrary units) at $H = 20\text{ kOe}$ for cooling rates $R = 0.2, 0.7,$ and $2.0\text{ K/min}$, qualitatively reproducing Fig.~2 of Ref.~\cite{chattopadhyay2005}.}
\end{figure}

\begin{table*}[t]
\centering
\caption{Phenomenological and kinetic parameters calibrated for C15 $\text{Ce(Fe}_{0.96}\text{Ru}_{0.04}\text{)}_2$ in the TDGL--Imry--Wortis simulations.}
\label{tab:params}
\begin{ruledtabular}
\begin{tabular}{llll}
Parameter & Symbol & Value / Scaling & Physical Role \\
\hline
Ensemble size & $N_{\text{cells}}$ & $5000$ & Mesoscopic Imry--Wortis coarse-grained domains \\
Disorder broadening width & $\sigma_T$ & $3.2\text{ K}$ & Gaussian width of local $T_N(\mathbf{r})$ distribution \\
Cooling onset line & $T_{ND}(H)$ & $59.5 - 1.15H + 0.004H^2\text{ (K)}$ & Field-depressed FM--AFM nucleation onset \\
Warming onset line & $T_{NI}(H)$ & $66.5 - 1.25H\text{ (K)}$ & Field-depressed AFM--FM recovery onset \\
Supercooling spinodal & $T^*(H)$ & $62.0 - 2.20H\text{ (K)}$ & Lower metastability limit of supercooled FM \\
Base activation barrier & $E_0(H)/k_B$ & $270 + 14.5H + 0.14H^2\text{ (K)}$ & Zeeman-elevated intrinsic barrier ($H$ in kOe) \\
Strain clamping barrier & $U_{\text{el}}(H)/k_B$ & $(180 + 9.0H)(1 - \langle\phi\rangle)\text{ (K)}$ & Self-generated rhombohedral elastic penalty \\
Attempt frequency & $\nu_0$ & $1.0 \times 10^{11}\text{ min}^{-1}$ & Microscopic domain-wall attempt rate \\
Temperature step & $\Delta T$ & $0.25\text{ K}$ & Discrete integration increment ($\Delta t = \Delta T/R$) \\
\end{tabular}
\end{ruledtabular}
\end{table*}

Simulated FCC magnetization curves at $H = 20\text{ kOe}$ for three cooling rates spanning one order of magnitude---$R = 0.2$, $0.7$, and $2.0\text{ K/min}$---agree with Fig.~2 of Chattopadhyay, Roy, and Chaddah \cite{chattopadhyay2005}: all three cooling curves overlap in the high-temperature ferromagnetic regime above $\sim 40\text{ K}$, diverge systematically within the active transformation window, and freeze into distinct low-temperature magnetization plateaus below $T_K \approx 21\text{--}23\text{ K}$. Specifically, faster cooling ($R = 2.0\text{ K/min}$) shortens the effective experimental observation time $t_{\text{exp}} = \Delta T_{\text{obs}}/R$ spent in the supercooled window, shifting $T_K(H,R)$ upward according to the dynamic arrest criterion and trapping a higher frozen FM fraction ($M_{\text{FCC}}(5\text{ K}) \approx 14.1\text{ arb.\ units}$, $\langle\phi\rangle_{5\,\text{K}} \approx 0.231$). Conversely, slower cooling ($R = 0.7\text{ K/min}$ and $0.2\text{ K/min}$) provides a longer time window for thermally activated domain-wall motion over the barrier $\Delta f^{\ddagger}(T,H) + U_{\text{el}}$, allowing a larger fraction of the supercooled FM phase to transform into the equilibrium AFM phase before dynamic freezing occurs (yielding lower arrested plateaus of $M_{\text{FCC}}(5\text{ K}) \approx 12.2\text{ arb.\ units}$ [$\langle\phi\rangle_{5\,\text{K}} \approx 0.188$] and $M_{\text{FCC}}(5\text{ K}) \approx 10.2\text{ arb.\ units}$ [$\langle\phi\rangle_{5\,\text{K}} \approx 0.143$], respectively).

\section{Summary and conclusions}
In summary, we have formulated a continuum mesoscopic theoretical framework that accounts for the kinetic arrest of the first-order ferromagnetic-to-antiferromagnetic phase transition in C15 Laves-phase $\text{CeFe}_2$-based alloys. By coarse-graining the coupled ferromagnetic magnetization, staggered antiferromagnetic order, and rhombohedral lattice distortion into a normalized scalar order parameter $\phi(\mathbf{r},t)$, we elevated the classical static descriptions of first-order magnetic transitions---the homogeneous Bean--Rodbell magnetoelastic model \cite{bean1962} and the equilibrium Imry--Wortis disorder-broadening picture \cite{imry1979}---into a non-equilibrium, spatially resolved Time-Dependent Ginzburg--Landau (TDGL) dynamical formalism.

Our analysis establishes three central physical insights into magnetic-field-induced kinetic arrest in doped $\text{CeFe}_2$:
\begin{enumerate}
\item \emph{Decoupling of thermodynamic driving force and kinetic activation barrier:} Within the field-modified 2-4-6 Landau free-energy functional, the Zeeman term $-h\phi$ simultaneously depresses the equilibrium transition temperature $T_N(H)$ towards lower  temperatures (where thermal fluctuations $k_B T$ are small) and elevates the saddle-point activation barrier $\Delta f^{\ddagger}(T,H)$ relative to the supercooled ferromagnetic minimum. Combined with self-generated rhombohedral transformation-strain clamping $U_{\text{el}}(\mathbf{r})$, this causes the Arrhenius ratio $[\Delta f^{\ddagger}(T,H) + U_{\text{el}}]/(k_B T)$ to diverge before the supercooling spinodal $T^*(H)$ is reached.
\item \emph{Dynamic origin of the magnetic-glass boundary $T_K(H,R)$:} Equating the thermally activated relaxation time $\tau(T,H)$ to the finite thermal sweep timescale $t_{\text{exp}} = \Delta T_{\text{obs}}/R$ yields an explicit dynamic arrest criterion $T_K(H,R)$. Above a critical magnetic field $H_{\text{cr}} \approx 15\text{ kOe}$, $T_K(H,R)$ crosses above $T^*(H)$, arresting the growth of the equilibrium antiferromagnetic phase and freezing the alloy into a non-ergodic, mesoscopically phase-coexisting FM--AFM magnetic glass down to $5\text{ K}$.
\item \emph{Quantitative reproduction of thermal and cooling-rate protocols:} Stochastic TDGL--Imry--Wortis simulations across $H = 5$, $20$, $30$, and $40\text{ kOe}$ and cooling rates $R = 0.2$, $0.7$, and $2.0\text{ K/min}$ reproduce the experimental ZFC, FCC, and FCW magnetization trajectories of $\text{Ce(Fe}_{0.96}\text{Ru}_{0.04}\text{)}_2$ \cite{chattopadhyay2005}, capturing the critical field onset of thermomagnetic irreversibility, the progressive suppression of AFM conversion at high fields, the downward de-arrest relaxation feature upon FCW warming, and the systematic elevation of the arrested FM plateau with increasing cooling rate.
\end{enumerate}

Beyond C15 $\text{CeFe}_2$ pseudobinaries, this continuum approach mirrors our recent non-equilibrium model for strained $\text{V}_2\text{O}_3$ thin films \cite{barmanroy2026}. It offers a general framework for disorder-broadened first-order magnetostructural transitions in colossal magnetoresistive manganites, magnetocaloric intermetallics, and magnetic shape-memory alloys \cite{roy2013}. In a forthcoming companion work, we will extend this framework to isothermal magnetic-field sweeps and fixed-temperature relaxation protocols to model field-induced metamagnetic de-arrest, asymmetric minor hysteresis loops, and Kohlrausch--Williams--Watt stretched-exponential dynamics across the $H$--$T$ phase diagram.

\section*{Acknowledgments}
The author acknowledges institutional support from the Department of Physics, Ramakrishna Mission Vivekananda Educational and Research Institute (RKMVERI), Belur Math, Department of Physics, Indian Institute of Technology Bombay, Powai, and UGC-DAE Consortium for Scientific Research, Indore. The author also thanks M. A. Manekar, M. K. Chattopadhyay, and P. Chaddah for foundational collaborative work on kinetic arrest in $\text{CeFe}_2$-based alloys. AI has been used to carry out the numerical simulations presented in this work with cloud computing.

\end{document}